\documentclass[12pt, notitlepage]{article}
\usepackage{amsmath,amsthm,amssymb,amscd,array,colortbl,epsfig,url}

\usepackage{pgfplots}
\usepackage{tikz}
\usetikzlibrary{arrows,intersections}

\usepackage{fullpage}
\usepackage[parfill]{parskip}
\usepackage[linkcolor=red,citecolor=green,urlcolor=magenta,bookmarks=false,hypertexnames=true]{hyperref}
\usepackage{times}

\usepackage[ruled,vlined,linesnumbered]{algorithm2e}
\usepackage{aliascnt}
\usepackage{cleveref}

\newtheorem{theorem}{Theorem}[section]
\newaliascnt{lemma}{theorem}
\newtheorem{lemma}[lemma]{Lemma}
\aliascntresetthe{lemma}

\newtheorem{corollary}[theorem]{Corollary}

\newtheorem{definition}[theorem]{Definition}

\crefname{theorem}{theorem}{theorems}
\Crefname{theorem}{Theorem}{Theorems}
\crefname{lemma}{lemma}{lemmas}
\Crefname{lemma}{Lemma}{Lemmas}

\usepackage{framed}

\renewenvironment{proof}[1][Proof]
     {\begin{leftbar} \textbf{{#1}.} }
     {\end{leftbar}}

\DeclareMathOperator*{\EE}{\mathbb{E}}

\def\PP{{\mathbb P}}

\def\VV{{\mathbb V}}

\usepackage{xspace}

\newcommand{\expp}[1]{\exp\left( -\Omega\left( {#1} \right)\right)}
\def\dense{d}
\def\constr{P}
\def\inst{\mathcal I}

\def\weight{w}
\def\std{\sigma}

\newcommand{\avginst}[1]{\bar {#1}}

\def\full{\alpha}
\def\part{\beta}
\newcommand\assign[2]{
  {#1}_{#2}}
\def\remain{\gamma}

\def\subinst{\inst_S}

\def\ewp{\text{ except with probability }}

\newcommand\restr[2]{{
  \left.\kern-\nulldelimiterspace % automatically resize the bar with \right
  #1 % the function
  \vphantom{\big|} % pretend it's a little taller at normal size
  \right|_{#2} % this is the delimiter
  }}

\newcommand{\deftext}[1]{\textbf{#1}}

\def\<{{\langle}} \def\>{{\rangle}}       % Inner product
\def\lags{lags}
\def\debt{debt}
\begin{document}

\title{Semi-random MAX-$k$-CSP in $(2 - \epsilon)^n$ Time}
\author{Joseph Swernofsky
  \and Chen Xu}
\date{\today}

\maketitle

\begin{abstract}
  We analyze a natural branch and bound algorithm for exactly solving MAX-$k$-CSP. We prove that this runs in $(2 - \epsilon)^n$ time and polynomial space for instances drawn from a wide variety of semi-random distributions.
\end{abstract}

\smallskip

% Introduction -------------------------------------------------------------
\section{Introduction}

We study weighted MAX-$k$-CSP. An instance has variables
$x\in\{\pm1\}^n$, constraints
$C:\{\pm1\}^n\to\{\pm1\}$ each depending on at most $k$ literals, and weights $w_C$ written in binary. Its
objective is
$\inst(x)=\sum_Cw_CC(x)$, and the problem asks us to compute
$\max_x\inst(x)$.

The Strong Exponential Time Hypothesis (SETH) asserts that, for every
$\epsilon>0$, there is an integer $k$ for which no algorithm decides $k$-SAT
in time $O(2^{(1-\epsilon)n})$ \cite{IP01}. This motivates a stronger question
for maximization: can MAX-$k$-SAT require $2^{n-o(n)}$ time for some fixed
$k$?

Several works have tried to answer this question, and we point the reader to \cite{SSTT17} for a table summarizing existing results. In short, algorithms running in $2^{n(1 - o_k(1))}$ exist in a number of special cases. Consider an instance $\inst$ and the parameters $M$ equal to $\max \inst$, $L$ equal to the total number of variable occurrences, and $m$ equal to the number of constraints. There are algorithms running in time $2^{O(M)}, 2^{O(L)}$, and $2^{O(m)}$, so if any of these parameters is small enough then there is an exponential speedup.

One can also consider $\dense$, equal to the maximum number of
times any variable occurs. Prior work gives exponential speedups for every
fixed $\dense$ \cite{SSTT17,CS15}. The best bounds are
$2^{n(1-\widetilde O(\dense^{-1/2}))}$ time and exponential space, or
$2^{n(1-\widetilde O(\dense^{-1}))}$ time and polynomial space
\cite{SSTT17,CS15}.

We present a simple threshold-based algorithm for solving CSP instances and establish that it performs well on MAX-$k$-CSP. Our algorithm chooses a subset $x_S$ of variables and evaluates all partial assignments on $x_S$ on the constraints fully determined by $S$. At the global maximum and under any full assignment all partial derivatives must be positive. Hence if our partial assignment has many highly negative derivatives so far, it is very unlikely that this situation can be salvaged by the remaining constraints. We prune these assignments and only explore assignments on $[n] \setminus S$ for promising $x_S$.

We prove that this solves certain families of semi-random MAX-$k$-CSP
instances faster than the naive $\tilde O(2^n)$ time. Our model is that an adversary chooses an arbitrary $k$-CSP instance $\Phi$ and then the signs of all literals are flipped independently with probability $\frac 1 2$.
Feige~\cite{Feige07} introduced the analogous model for 3CNF, with an
additional parameter $\epsilon$ for the probability of flipping a literal.
He gives a polynomial-time algorithm for refuting sufficiently dense formulas;
we instead fix $\epsilon=1/2$ and compute the exact optimum in exponential time.

\begin{theorem}
  \label{thm:bal}
  Let $\Phi$ be a weighted $k$-CSP instance that depends on $n$ variables. Pick a random instance $\inst(\Phi)$ by flipping the sign of each literal in $\Phi$ with probability $\frac 1 2$. \Cref{alg:derivative} runs in $2^{n} \expp{n}$ deterministic time and polynomial space and outputs $\max \inst$ except on a fraction $\expp{n}$ of the random $\inst$.
\end{theorem}

A line of related work studies different algorithmic guarantees under similar
perturbation models. Abascal et al.~\cite{AbascalGK21} use the semi-random
model closest to ours: the adversary chooses the constraint scopes and the
negation patterns are uniformly random. Their main technical result is a
polynomial-time strong refutation algorithm for sufficiently dense odd
$k$-XOR instances, where the adversary chooses the left-hand sides and the
right-hand sides are random; their XOR principle extends the refutation
algorithm to all Boolean CSPs. Thus they certify an upper bound on the
optimum, rather than compute its exact value.

Guruswami et al.~\cite{GuruswamiKM22} study strong refutation in Feige's
smoothed model, where independent noise flips each literal with probability
$\epsilon$, which need not equal $1/2$. They give time-density tradeoffs for
certifying upper bounds on the optimum of Boolean CSPs, again rather than
exact optimization.
Chen et al.~\cite{ChenGVYZ20} instead perturb the constraint weights and bound
the smoothed running time of the FLIP algorithm for MAX-CUT and binary
MAX-CSP. Their use of single-variable improvements is related to our
derivative conditions, but their algorithm stops at a local optimum.
Coppersmith et al.~\cite{CGHS04} draw the constraint scopes as well as their
signs at random and study the value and phase transitions of random MAX-SAT
and MAX-CUT as the density varies. In contrast, our constraint scopes,
predicates, and weights are adversarial; only the literal signs are random,
and we compute the exact global optimum.

The most natural types of random instances for MAX-$k$-CSP are those where a fixed predicate is chosen and each of the $(2n)^k$ possible constraints is listed. Then either a fixed number $f(n)$ are selected as a uniformly random subset or multiset, or each constraint is included with a fixed probability $p(n)$. All of these produce instances with essentially identical statistical properties. When we initially analyzed the branch and bound algorithm we were easily able to prove an exponential speedup on these natural random families. In fact, with some work we can achieve this speedup on the much wider class of generalized random families of the form $\inst(\Phi)$. Furthermore, we believe that this branch and bound algorithm provides an exponential speedup for arbitrary instances with arbitrary constraints, though we were not able to prove this.

% Preliminaries ------------------------------------------------------------
\section{Preliminaries}

We work with functions of $n$ variables $x = (x_i)_{i \in [n]}$ taking values over $\pm 1$. We write $x_S$ for a subset of variables using indices $j \in S \subseteq [n]$ and $x^S$ for the monomial $\prod_{i \in S} x_i$. Let $f$ denote a multivariate integer polynomial of $x$.

$$f(x) = \sum_{S \subseteq [n]} a_S x^S$$

We use letters $S, T$ for subsets of $[n]$, we use $y, z$ for subsets of formal variables, and we use $\full, \part, \remain$ for assignments to sets of variables. Given an assignment $\part$ to a subset the variables $y$, we write $\assign f \part$ for the function on $\{ \pm 1 \}^{x \setminus y}$ which, given $\remain$, returns $f(\part, \remain)$. We write $\full_S$ for the assignment $\full$ gives when restricted to $S$.

A \deftext{predicate} on $k$ bits is an arbitrary function $\constr : \{\pm 1\}^k \rightarrow \{\pm 1\}$, where the inputs are viewed as the values of literals $\pm x_i$. A \deftext{$\constr$-constraint} is a function on $\{\pm 1\}^n$ obtained by applying $\constr$ to a particular ordered list of literals of $x$.

An \deftext{instance} is a list of pairs $(C, \weight_C)$ where $C$ is a constraint and $\weight_C$ is a positive number encoded in binary which we call the \deftext{weight} of that constraint, and note that the constraints can use different predicates $\constr$. Note that we use integer weights just for simplicity. Because we will have polynomially many terms and perform only addition, subtraction, multiplication, and comparison; we could also handle rational weights and lose only a polynomial in the runtime, compared to the dominant $\exp(n)$ term in our main theorem. We often treat an instance as a function $\inst(x)$ equal to the sum of its constraints $\sum_C \weight_C C(x)$. We are interested in solving the problem MAX-$k$-CSP as quickly as possible, which is to output $\max_x \inst(x)$ when each predicate in $\inst$ is on at most $k$ bits. We allow randomness in our algorithm but wish to obtain the exact answer with high probability.

For an assignment $\full$ and index $v$, let $\full^{\oplus v}$ be obtained by flipping $\full_v$. Before the random literal signs are chosen, call $v$ \deftext{active} in a
constraint $C$ if $C(\alpha) \neq C(\alpha^{\oplus v})$ for some signs $\inst$ and some $\alpha$.
Let $A_C$ be the set of active variables in $C$. This set depends only on the
predicate and its scope. We discard variables which are not active in any
constraint, so every remaining variable belongs to some $A_C$.

For $v\in A_C$, define the \deftext{contribution at $C$} by
\[
  D_{C,v}(\full)
  := \frac{\weight_C}{2}
     \left(C(\full)-C(\full^{\oplus v})\right)
\]
and define the \deftext{derivative} by
\[
  D_v(\full)
  := \sum_{C:\,v\in A_C}D_{C,v}(\full)
  = \frac{\inst(\full)-\inst(\full^{\oplus v})}{2}
\]
In particular, every global maximum satisfies $D_v(\full)\ge0$ for every $v$. For a partial assignment $\part\in\{\pm1\}^S$ and $v\in S$, let the
\deftext{internal contribution} be
\[
    D_v^{\mathrm{in}}(\part)
    = \sum_{\substack{C:\,v\in A_C\\A_C\subseteq S}}
      D_{C,v}(\part)
\]
This is well-defined on $\part$ because every active variable of each constraint
in the sum lies in $S$. For a complete assignment $\full$, define its
\deftext{external contribution} at $v$ by
\[
    D_v^{\mathrm{out}}(\full)
    = D_v(\full) - D_v^{\mathrm{in}}(\full_S)
\]

\begin{lemma}\label{lem:one-clause}
Fix a constraint $C$, an active variable $v\in A_C$, and a complete assignment
$\full$.
Over the random signs of the literals in $C$, the random variable
$D_{C,v}(\full)$ is symmetric about zero and
\[
  \PP\left[D_{C,v}(\full)\ne0\right]\ge2^{1-k}
\]
For fixed $\full,v$, the contributions from different constraints are independent.
\end{lemma}

\begin{proof}
Since $v$ is active in $C$, its value differs at at least one pair
$\alpha,\alpha^{\oplus v}$. Pairing every $\alpha$ with
$\alpha^{\oplus v}$ proves symmetry and gives at least two signed inputs with a
nonzero contribution.

Different constraints have independent choices of signs, so they sample
independent signed inputs.
\end{proof}

\subsection{Instance parameters and the random model}

We say that the sum of weights for constraints where $x_i$ is active is the \deftext{weight} $\weight_i$ of $x_i$. We write $\VV_i(\inst)$ for the sum, over clauses $C$ where $x_i$ is active, of $\weight_C^2$. Call this the \deftext{variance} of $\inst$ under $x_i$, and let
$$\std_i(\inst) := \sqrt {\VV_i(\inst)}$$
We always order the variables so $\std_i(\inst)$ is monotonically decreasing in $i$. We write $|\inst| := \sum_{C \in \inst} \weight_C$ for the sum of weights of constraints and $\VV(\inst) := \sum_{C \in \inst} \weight_C^2$ for the sum of squares of weights. Note that $k|\inst| \le \sum_{i \in [n]} \weight_i$ and $\VV(\inst) \le k \sum_{i \in [n]} \VV_i(\inst)$. We will sometimes omit $\inst$ when it is clear from context.

Any asymptotic $\Omega$ in this paper treats $k$ as a constant, but not the balance $a$ or small $\epsilon$, unless otherwise specified. An expression of the form $\Omega_k$ instead treats $k$ as a variable and does not involve $n$.

For instance $\inst$ let $\subinst := \{C : A_C\subseteq S\}$. Our first result deals with semi-random instances based on an adversarially-chosen instance $\Phi$.

  Fix a weighted CSP instance $\Phi$ on $n$ variables. A \deftext{random instance $\inst(\Phi)$} is a random instance obtained from $\Phi$ by flipping the sign of each literal with probability $\frac 1 2$.

It will be helpful to have $\EE (\inst(\full)) = 0$ over these instances, so from this point forward we shift every constraint $C$ based on predicate $P$ by $\avginst P := \EE P$ so that $\EE C = 0$.

% Choosing the completion variables ----------------------------------------
\section{Choosing the completion variables}\label{sec:splitter}

We choose the set $S$ of variables to fix using only the scopes and weights, before choosing $\inst$. Let $S$ contain the variables with largest $\VV_v$,
breaking ties by index, and leaving $r$ leftover variables. Set $R :=[n]\setminus S$.

\begin{lemma}\label{lem:splitter}
Let $a>0$. Then for $v \in S$ we have
\[
    \VV_v(\inst\setminus\subinst) \le a\VV_v(\inst)
    \text{ except for at most } \frac{k |R|}{a} \text{ elements}
\]
\end{lemma}

\begin{proof}
To see this we consider ratios $\frac{\VV_v(\inst\setminus\subinst)}{\VV_v(\inst)}$. Let $t$ be the smallest $\VV_u$ that we add to $S$.
\begin{align*}
    \sum_{v\in S}
      \frac{\VV_v(\inst\setminus\subinst)}{\VV_v(\inst)}
    &\le
      \sum_{v\in S}\sum_{u\in R}
      \frac{\sum_{C:\,u,v\in A_C}w_C^2}{\VV_v(\inst)}
    && \text{expand all terms in } \inst \setminus \inst_S \text{ that contain } v\\
    &<
      \sum_{u\in R}
      \frac{\sum_{C:\,u\in A_C}|A_C| w_C^2}
           {t}
    && \VV_v \ge t \\
    &\le k \sum_{u \in R} \frac {\VV_u(\inst)} {t} \\
    &\le k |R|
    && \VV_u \le t
\end{align*}
Finally, note that we count $v$ only when $\frac{\VV_v(\inst\setminus\subinst)}{\VV_v(\inst)}$ is at least $a$.
\end{proof}
Define $T_a
    = \left\{
      v\in S:
      \VV_v(\inst\setminus\subinst)
      < a\VV_v(\subinst)
    \right\}$
\begin{corollary}\label{cor:splitter}
    For $a < 1$ we have
\[
|T_a| \ge n - \frac {2k + a} a |R|
\]
\end{corollary}
\begin{proof}
Consider indices that fall outside $T$:
    \begin{align*}
    (1+a)\VV_v(\inst\setminus\subinst)
    &\ge a\left(
      \VV_v(\subinst)+\VV_v(\inst\setminus\subinst)
    \right)\\
    \VV_v(\inst\setminus\subinst)
    &\ge\frac{a}{1+a}\VV_v(\inst)\\
    &>\frac{a}{2}\VV_v(\inst)
\end{align*}
  Apply \Cref{lem:splitter} to see that at most $\frac {2k} a |R|$ variables are in $S \setminus T$ and the claim is proved.
\end{proof}

\subsection{Parameters and contributions}

To state the algorithm formally, we need to specify a few constants. These are not optimized,
though we believe it would be difficult to greatly improve the dependence on $k$ to, say, polynomial.
Set
\begin{align*}
    p&:=\min\{2^{-7},2^{-k-3}\}\\
    K&:=4\sqrt{k/p}\\
    \eta&:=\frac{p}{K^2} = \frac{p^2}{16k}\\
    r&:=\left\lfloor\frac{\eta}{6k} n\right\rfloor
\end{align*}
Then $4p\le2^{1-k}$, so \Cref{lem:one-clause} allows us to apply \Cref{lem:anti}
with $q=p$. Let $T:=T_{\eta}$. Since $p\le1$ and $k\ge1$, we have
$\eta < 1$. We apply \Cref{cor:splitter} and calculate
\[
\begin{aligned}
    |T|
    &\ge n-\frac{2k + \eta}{\eta} r\\
    &> \left(1- \frac {2k + 1} {6k} \right)n\\
    &\ge \frac n 2
\end{aligned}
\]
This will be useful later.

\subsection{Algorithm}

Our intuition is that the contribution from each term is mostly independent, so after assigning the variables in $S$ we expect $D_v(\alpha)$ to be roughly $D_v^{\mathrm{in}}(\alpha_S)$ plus an error on the order of $\sqrt{\VV_v(\inst\setminus\subinst)}$. For $v\in T$, say that $\part$ \deftext{\lags} at $v$ when
\[
    D_v^{\mathrm{in}}(\part)
    < -K\sqrt{\VV_v(\inst\setminus\subinst)}
\]
If $\part$ \lags{} at $v$ and a completion $\full$ satisfies
$D_v(\full)\ge0$, then $D_v^{\mathrm{out}}(\full) > K\sqrt{\VV_v(\inst\setminus\subinst)}$. Define the \deftext{\debt} of $\part$ by
\[
    \operatorname{\debt}(\part)
    =
    \left|\left\{
      v\in T:
      \part\text{ \lags{} at }v
    \right\}\right|
\]
Our algorithm completes $\part$ when
$\operatorname{\debt}(\part)\le \frac p 2 |T|$. Finally, let $L_{\max} := 2^{\,|S|-\frac{p^2}{16k}|T|}$.

\begin{algorithm}[H]
\caption{Local-derivative pruning}
\label{alg:derivative}
\KwIn{A weighted random CSP instance $\inst(\Phi)$}
  \KwOut{$\max_x \inst(x) \ewp \exp{\Omega(-n)}$}

Compute the active sets $A_C$, variances $\VV_v(\inst)$, and sets $S$ and $T$ as above

\If{$r=0$ \textnormal{ or } $\frac{p^2}{16k}|T|<1$}{
    Compute $\displaystyle\max_x \inst(x)$ by exhaustive search
    \Return $\displaystyle\max_x \inst(x)$
}

$M\gets-|\inst|$\;

\ForEach{$\part\in\{\pm1\}^{S}$ in lexicographic order}{
    \If { $\operatorname{\debt}(\part) > \frac{p}{2}|T|$\nllabel{line:prune}}{
      Skip this assignment
    }
    \If{at least $L_{\max}$ assignments have been checked}{
        \Return \texttt{0}
    }
    \ForEach{$\remain\in\{\pm1\}^{R}$}{
        $M\gets
        \max\!\left\{M,\inst(\part,\remain)\right\}$
    }
}

\Return $M$
\end{algorithm}

% Local-derivative pruning -------------------------------------------------
\section{Local-derivative pruning}\label{sec:main-proof}

This section gives the deterministic algorithm and proves \Cref{thm:bal}.
For each partial assignment, the algorithm counts the variables at which its
internal contribution is far below zero. We show that few partial assignments have a
small count, while the restriction of every global maximum has a small count
with probability $1-\expp n$.

\subsection{Intuition}
Over the random signs in $\inst$, a typical assignment $\alpha$ will have score $\inst(\alpha) = 0$, but the best assignment $\alpha_M$ will have score closer to $M = \sqrt{\VV(\inst)}$. The best assignment will reach about $\frac M 2$ after assigning variables that cover $\frac 1 4$ of the variance. We would naturally expect a Chernoff bound to show that the chance $\inst_S((\alpha_M)_S)$ falls below $\frac M 4$ is $\exp(-\Omega(n))$. We would also expect that, for a typical assignment $\alpha$, the chance $\inst_S(\alpha_S)$ rises above $\frac M 4$ is also $\exp(-\Omega(n))$. Hence we should be able to discard partial assignments $\beta$ on $S$ performing worse than $\frac M 4$ at this point and get an exponential runtime savings.
\begin{center}
% Figure: partial-score heuristic ------------------------------------------
\begin{tikzpicture}[
    x=1cm,
    y=1cm,
    >=stealth,
    every node/.style={font=\small}
]
  \draw[->] (0.5,0.35) -- (13.2,0.35);
  \node[below] at (1.0,0.35) {$\emptyset$};
  \node[below,align=center] at (6.0,0.35)
    {$S$};
  \node[below] at (12.2,0.35) {[n]};

  \draw[densely dashed,gray] (6.0,0.65) -- (6.0,5.45);

  \foreach \ymid/\yend in
    {0.82/1.02,1.00/0.78,1.16/1.18,1.30/0.92,0.70/1.30} {
    \draw[gray!65]
      (1.0,1.0)
      .. controls (2.8,1.05) and (4.4,\ymid) .. (6.0,\ymid)
      .. controls (8.2,\ymid) and (10.2,\yend) .. (12.2,\yend);
  }

  \draw[very thick,blue]
    (1.0,1.0)
    .. controls (2.9,1.25) and (4.6,3.05) .. (6.0,3.65)
    .. controls (8.3,4.35) and (10.1,5.05) .. (12.2,5.15);
  \fill[blue] (6.0,3.65) circle (2.2pt);
  \fill[blue] (12.2,5.15) circle (2.2pt);
  \node[blue,above left] at (10.8,4.92) {$\alpha_M$};

  \draw (5.86,1.0) -- (6.14,1.0)
    node[left=5pt] {$0$};
  \draw (5.86,2.35) -- (6.14,2.35)
    node[left=5pt] {$M/4$};
  \draw (5.86,3.65) -- (6.14,3.65)
    node[left=5pt] {$M/2$};
  \node[right=5pt,blue] at (6.14,3.65)
    {$\inst_S((\alpha_M)_S)$};
  \node[right=5pt,blue] at (12.2,5.15) {$M$};

  \draw[very thick,red,dashed] (4.25,2.35) -- (7.75,2.35);
\end{tikzpicture}

\end{center}

This approach basically works if the weights $w_C$ are balanced enough, though we have to be careful about which variables we choose to set first. Unfortunately with arbitrary weights we can construct instances where this definitely fails. But fortunately we can save the approach by considering derivatives. Not only do we know the one fact that $M$ is large, we also know the $n$ additional facts that $D_v(\alpha_M) \ge 0$ for every $v$.

For a typical assignment $\alpha$, under the random signing $\inst$ each $D_v(\alpha)$ is also centered at 0 and has a significant chance of being negative, on the order of $\sqrt{\VV_v(\inst)}$. We use a standard Paley-Zygmund type anticoncentration to show this probability is at least some $p$. But $D_v$ has only a $\frac 1 2$ chance to even be negative so where will we find a Chernoff bound? To fix this we show that if we lower the bar to $\frac 1 2 \sqrt{\VV_v(\inst)}$ then at least $\frac p 2 n$ derivatives pass the bar and \emph{this} fails with probability only $\exp(-\Omega(n))$. This uses a read-$k$ concentration inequality -- since the constraints have arity $k$, each variable in the choice of $\inst$ affects only $k$ derivatives.

\subsection{Few partial assignments pass}

\begin{lemma}\label{lem:one-lag}
For every fixed $\part\in\{\pm1\}^S$ and $v\in T$,
\[
  \PP_\inst[\part\text{ \lags{} at }v]\ge p.
\]
\end{lemma}

\begin{proof}
We have $\VV_v(\subinst)>0$, as otherwise the definition of $T$ would also give
$\VV_v(\inst\setminus\subinst)=0$, contradicting that $v$ is active.

For each $C$ with $v\in A_C$ and $A_C\subseteq S$,
\Cref{lem:one-clause} says that $D_{C,v}(\part)$ is symmetric, takes
values in $\{-w_C,0,w_C\}$, and is nonzero with probability at least
  $2^{1-k}$. Distinct $C$ have independent $D_{C,v}$.
Their squared coefficients sum to
$\sum_{C:\,v\in A_C,\ A_C\subseteq S}w_C^2=\VV_v(\subinst)$.
Since $4p\le2^{1-k}$, \Cref{lem:anti} applies to
$D_v^{\mathrm{in}}(\part)$ with parameter $q=p$.
Since $v\in T$ and $K^2\eta=p$,
\begin{align*}
    K\sqrt{\VV_v(\inst\setminus\subinst)}
    &< K\sqrt{\eta\VV_v(\subinst)}\\
    &=\sqrt{p \VV_v(\subinst)}\\
\end{align*}
  This last equation is simply the threshold in \Cref{lem:anti}. Thus \Cref{lem:anti} implies that $\part$ \lags{} at
$v$ with probability at least $p$.
\end{proof}

\begin{lemma}\label{lem:list}
Let
\[
    L
    :=
    \left|\left\{
      \part\in\{\pm1\}^S:
      \operatorname{\debt}(\part)\le \frac p 2 |T|
    \right\}\right|
\]
Then
  \begin{equation}\label{eqn:pass-count}
    \EE_\inst L
    \le 2^{|S|+1}\exp\left(-\frac{p^2|T|}{2k}\right)
  \end{equation}
  If $\frac {p^2} {16k} |T| \ge 1$, then over the random instance $\inst$
\[
    L \le L_{\max} \ewp \expp n
\]
\end{lemma}

\begin{proof}
  Fix $\part\in\{\pm1\}^S$, and let $B_v$ indicate whether $\part$ \lags{} at
$v$. Reveal all
the random signs of one constraint together. The signs of $C$ affect
$B_v$ only for $v\in A_C$, so the variables
$\{B_v:v\in T\}$ form a read-$k$ family. Thus
$\sum_{v\in T}\EE B_v\ge p|T|$ by \Cref{lem:one-lag}, so \Cref{thm:readk} gives
\[
    \operatorname{\debt}(\part) > \frac p 2 |T|
    \ewp 2\exp\left(-\frac{p^2|T|}{2k}\right).
\]
Summing this probability over $\part\in\{\pm1\}^S$ gives \cref{eqn:pass-count}.
Next, let $x= \frac {p^2} {16k} |T|$. If the algorithm does not search
exhaustively, then $x\ge1$. Markov's inequality gives
\begin{align*}
    \PP_\inst[L>L_{\max}]
    &\le 2e^{-8x}2^x\\
    &\le e^{-(7-\ln2)x}\\
    &\le e^{-2x}\\
    &=\expp n
\end{align*}
  where the last equality uses $|T| = \Omega(n)$ and the fact that $p$ and $k$
are fixed constants.
\end{proof}

\subsection{Global maxima pass}

\begin{lemma}\label{lem:one-rescue}
For every fixed complete assignment $\full$ and $v\in T$,
  \begin{align}
    D_v^{\mathrm{out}}(\full)
        \le K\sqrt{\VV_v(\inst\setminus\subinst)} \label{eqn:rescue}\\
    \ewp e^{-K^2/2} \notag
  \end{align}
\end{lemma}

\begin{proof}
The random variable $D_v^{\mathrm{out}}(\full)$ is the sum of the terms
$D_{C,v}(\full)$ over constraints with $A_C\cap R\ne\varnothing$.
If there are no such terms then $D_v^{\mathrm{out}} = 0$ and we are done.
Otherwise, each term has mean zero by \Cref{lem:one-clause}, and changing signs in
one constraint changes the sum by at most $2w_C$.
Hence the claim follows from \Cref{thm:mcdiarmid}.
\end{proof}
Note that any tail bound decreasing in $K$ would suffice here, but would yield a worse dependence on $k$ in our final result.

\begin{lemma}\label{lem:survival}
Except for an $\expp n$ fraction of the random instances, every assignment
$\full$ satisfying $D_v(\full)\ge0$ for all $v$ also satisfies
\[
    \operatorname{\debt}(\full_S)\le \frac p 2 |T|
\]
\end{lemma}

\begin{proof}
Fix $\full$, and let $B_v$ indicate the rare event
$D_v^{\mathrm{out}}(\full)>K\sqrt{\VV_v(\inst\setminus\subinst)}$.
The random signs of $C$ occur only in $B_v$ for $v\in A_C$, so the indicators
form a read-$k$ family. \Cref{lem:one-rescue} and \Cref{thm:readk} together give, for every $J\subseteq T$,
\[
  \bigvee_{v \in J} (B_v \neq 1)
    \ewp \exp\left(-\frac{K^2/2}{k}|J|\right)
\]

Set $t=\frac p2|T|$.
Suppose an assignment $\alpha$ has $\operatorname{\debt}(\full_S)> t$ and also satisfies $D_v(\full)\ge0$ for every $v$. Let $J$ be the set of lagging positions. Then for each $v \in J$ we have
$
    D_v^{\mathrm{out}}(\full)
    >K\sqrt{\VV_v(\inst\setminus\subinst)}
$. Taking a union bound over all $\full$ and all $J$ gives
\begin{align*}
    &\PP_\inst\left[
      \exists\full:
      \forall v. D_v(\full)\ge0\
      \ \text{and}\
      \operatorname{\debt}(\full_S)> \frac p 2 |T|
    \right]\\
    &\qquad\le
      2^n\sum_{\substack{J\subseteq T\\ |J|>t}}
      \exp\left(-\frac{K^2/2}{k} |J| \right)\\
    &\qquad\le
      \exp\left(
        (n+|T|)\ln2
        -\frac{1}{2k} \cdot \frac {16k} p \cdot \frac p 2 |T|
      \right)\\
    &\qquad\le
      \exp\left[
          (\ln 2) n
          - (4 - \ln 2) |T|
      \right]\\
    &\qquad= \expp n
\end{align*}
The last inequality uses $|T| \ge \frac n 2$. %$\ln2<\frac 3 4$.
\end{proof}

Finally we are ready to prove the main theorem.

\begin{proof}[Proof of \Cref{thm:bal}]
\Cref{lem:list} guarantees that the algorithm considers only an $\expp n$ fraction of assignments $\beta$.
  In this case, we complete at most $2^{|S|}$ prefixes $\beta$, or at most $L_{\max}2^r = 2^{n-r}+2^{n-\eta|T|} = 2^n \expp n$ assignments $\alpha$ overall. Evaluating the instance and derivatives takes only polynomial time, so the overall runtime is $2^n \expp n$.

\Cref{lem:survival} guarantees that an assigment $\alpha$ achieving the global maximum will have $\alpha_S$ kept in \cref{line:prune}.
If this happens we then discover $\inst(\alpha) = \max\inst$.

Each of these fails with probability at most $\expp n$ over the random signing of literals in $\inst$, so we output the correct answer $\ewp \expp n$.
\end{proof}

% Conclusion ---------------------------------------------------------------
\section{Conclusion}

In this paper we explored the ability of a branch and bound algorithm to exactly solve MAX-$k$-CSP faster than $2^n$ time. We established that for a wide class of random families of instances this solves individual instances, with very high probability, in $2^{n} \expp{n}$ time. %Furthermore, we showed that this solves worst case instances with $\dense$ constraints per variable in $2^{n} \expp{\dense^{-1/2}}$ time and polynomial space, provided that all predicates are odd, such as MAX-$k$-LIN for odd $k$.

This leaves a natural open question. Can the pruning approach be extended to arbitrary worst-case instances? An adversarial instance can force the instance maximum to be very close to its mean so that pruning doesn't help much, but this requires a great deal of structure. For example the value of a max cut on a complete graph is very close to half the number of edges. Does this structure leave a signature somewhere, such as in the fourier spectrum?

We also considered higher order derivatives and tests on the Hamming ball around an assignment, but this leads to an optimization problem essentially as hard as the original one. Finally we wonder, as an intermediate goal, can one handle a random instance where each literal is $p$-biased toward a starting value?

\section*{Acknowledgements}

Arxiv version. Joseph thanks Yuval Filmus for pointing him to a book on tail bounds. He thanks Dor Minzer, who Yuval introduced him to, for suggesting decoupling. Finally, he thanks Per Austrin and Johan H{\aa}stad for many helpful discussions.

\appendix
% Appendix: probabilistic tools --------------------------------------------
\section{Probabilistic tools}\label{app:probability}

\begin{theorem}[McDiarmid's inequality \cite{Mcd89}]
\label{thm:mcdiarmid}
Let $X = (X_1)_{i \in [N]}$ be independent random variables and let
$Y=f(X)$. Suppose that changing only $X_j$ changes $Y$ by at most
$c_j$. Then, for every $t>0$,
\[
    Y-\EE Y < t
    \ewp \exp\left(-\frac{2 t^2}{\sum_jc_j^2}\right)
\]
\end{theorem}

\begin{definition}[Read-$k$ family]
Indicators $(B_i)_{i \in [m]}$ form a \deftext{read-$k$ family} if they are
functions of independent random variables $(X_i)_{i \in [N]}$ and each $X_j$
affects at most $k$ indicators.
\end{definition}

\begin{theorem}[Read-$k$ bounds \cite{GavinskyLSS15}]
\label{thm:readk}
Let $(B_i)_{i \in [m]}$ form a read-$k$ family.
Suppose $\EE B_i\ge p$ for every $i$ and let $\rho < p$, then
\[
    \sum_iB_i > \rho m
    \ewp 2\exp\left(-\frac{2(p-\rho)^2m}{k}\right)
\]
If instead $\EE B_i\le q$ for every $i$, then
\[
  \bigvee_{i \in [m]} (B_i \neq 1) \ewp q^{m/k}
\]
\end{theorem}

\begin{lemma}[Gain anti-concentration]\label{lem:anti}
  Let $0<q\le \frac 1 {96}$, and let $\{Z_j\}_{j \in [t]}$ be independent
symmetric random variables such that
$Z_j\in\{-a_j,0,a_j\}$ and
$\PP[Z_j\ne0]\ge4q$. Then
  \[
    \PP\left[
      \sum_jZ_j\le-\sqrt{q\sum_ja_j^2}
    \right]\ge q
  \]
\end{lemma}

\begin{proof}
Define
  \[
  Z :=\sum_jZ_j \qquad
  \sigma^2 :=\EE Z^2 \qquad
  V :=\sum_ja_j^2
\]
Independence and symmetry give $\sigma^2\ge4qV$ and
$\EE Z^4\le(3+(4q)^{-1})\sigma^4$. If $V=0$ then every $Z_j=0$ and the
desired probability is $1$. Suppose $V>0$, and let
$A=\{|Z|\ge\sigma/2\}$. By
Cauchy--Schwarz,
\begin{align*}
    \sigma^2
    &=\EE[Z^2\mathbf{1}_{A^c}]+\EE[Z^2\mathbf{1}_A]\\
    &\le\frac{\sigma^2}{4}
      +\sqrt{\EE Z^4\,\PP[A]}\\
    \PP[A]
    &\ge\frac{9\sigma^4}{16\EE Z^4}\\
    &\ge\frac{9}{16(3+(4q)^{-1})}\\
    &=\frac{9q}{4(1+12q)}\\
    &\ge\frac{9q}{4(1+\frac 1 8)}\\
    &=2q
\end{align*}
  Hence by symmetry, we have $\PP[Z\le-\frac \sigma 2] \ge q$.
Since $\sigma^2\ge4qV$, we also have $\sqrt{qV}\le\frac \sigma 2$. Hence the event
$Z\le-\frac \sigma 2$ is contained in the event $Z\le-\sqrt{qV}$, which proves
$\PP[Z\le-\sqrt{qV}]\ge q$.
\end{proof}

% References ---------------------------------------------------------------

\batchmode
\end{document}